\documentclass[twocolumn]{aastex631}

\usepackage{comment}

\usepackage{amsmath}

\graphicspath{{./}{figures/}}

\begin{document}

\title{Support for sub-Neptune Cool Dayside Temperatures:\\ The Null Detection of an Eclipse of GJ 3470b with JWST}

\correspondingauthor{Laura Flagg}
\email{laura.s.flagg@gmail.com}

\author[0000-0001-6362-0571]{Laura Flagg}
\affiliation{Department of Astronomy \& Astrophysics, 525 Davey Laboratory, The Pennsylvania State University, University Park, PA 16802, USA}
\affiliation{Center for Exoplanets and Habitable Worlds, 525 Davey Laboratory, The Pennsylvania State University, University Park, PA 16802, USA}

\author[0000-0001-7836-1787]{Jake D.~Turner}
\affiliation{Department of Astronomy \& Carl Sagan Institute, Cornell University, Ithaca, NY 14853, USA}

\author[0000-0001-5349-6853]{Ray Jayawardhana}
\affiliation{Department of Astronomy, California Institute of Technology, Pasadena, CA 91125, USA}

\author[0000-0002-4945-1860]{V. Abby Boehm}
\affiliation{Department of Astronomy \& Carl Sagan Institute, Cornell University, Ithaca, NY 14853, USA}

\author[0000-0002-8211-6538]{Ryan Challener}
\affiliation{Department of Astronomy \& Carl Sagan Institute, Cornell University, Ithaca, NY 14853, USA}

\author[0000-0002-2195-735X]{Louis-Philippe Coulombe}
\affiliation{Planétarium de Montréal, Espace pour la Vie, 4801 av. Pierre-de Coubertin, Montréal, Canada}
\affiliation{Trottier Institute for Research on Exoplanets, Department of Physics, Université de Montréal, Montréal, Canada}

\author[0000-0002-3263-2251]{Guangwei Fu}
\affiliation{Department of Physics and Astronomy, Johns Hopkins University, 3400 N. Charles Street, Baltimore, MD 21218, USA}

\author[0000-0002-6780-4252]{David Lafrenière}
\affiliation{Trottier Institute for Research on Exoplanets, Department of Physics, Université de Montréal, Montréal, Canada}
\affiliation{Département de Physique, Université de Montréal, 1375 Avenue Thérèse-Lavoie-Roux, Montréal, QC, H2V 0B3, Canada}

\author[0000-0002-8507-1304]{Nikole Lewis}
\affiliation{Department of Astronomy \& Carl Sagan Institute, Cornell University, Ithaca, NY 14853, USA}

\author[0000-0003-0475-9375]{Lo\"ic Albert}
\affiliation{Trottier Institute for Research on Exoplanets, Department of Physics, Université de Montréal, Montréal, Canada}
\affiliation{Département de Physique, Université de Montréal, 1375 Avenue Thérèse-Lavoie-Roux, Montréal, QC, H2V 0B3, Canada}

\author[0000-0003-4987-6591]{Lisa Dang}
\affiliation{Waterloo Centre for Astrophysics and Department of Physics and Astronomy, University of Waterloo; Waterloo, Ontario, Canada N2L 3G1}
\affiliation{Département de physique and Institut Trottier de recherche sur les exoplanètes, Université de Montréal, C.P. 6128, Succ. Centre-ville,
Montréal, H3C 3J7, Québec, Canada}

\author[0000-0002-6773-459X]{Doug Johnstone}
\affiliation{NRC Herzberg Astronomy and Astrophysics, 5071 West Saanich Road, Victoria, BC, V9E 2E7, Canada}
\affiliation{Department of Physics and Astronomy, University of Victoria, Victoria, BC, V8P 5C2, Canada}

\author[0000-0002-0436-1802]{Lisa Kaltenegger}
\affiliation{Department of Astronomy \& Carl Sagan Institute, Cornell University, Ithaca, NY 14853, USA}

\author[0009-0007-1562-2944]{Gillis Lowry}
\affiliation{Department of Astronomy \& Carl Sagan Institute, Cornell University, Ithaca, NY 14853, USA}
\affil{Department of Physics $\&$ Astronomy, San Francisco State University, San Francisco, CA 94132 USA}

\author[0000-0002-8573-805X]{Stefan Pelletier}
\affiliation{Observatoire astronomique de l'Université de Genève, 51 chemin Pegasi 1290 Versoix, Switzerland}

\author[0000-0002-2875-917X]{Caroline Piaulet-Ghorayeb}
\altaffiliation{E. Margaret Burbidge Postdoctoral Fellow}
\affiliation{Department of Astronomy \& Astrophysics, University of Chicago, 5640 South Ellis Avenue, Chicago, IL 60637, USA}

\author[0000-0002-3328-1203]{Michael Radica}
\altaffiliation{NSERC Postdoctoral Fellow}
\affiliation{Department of Astronomy \& Astrophysics, University of Chicago, 5640 South Ellis Avenue, Chicago, IL 60637, USA}

\author[0000-0001-9987-467X]{Jared Splinter}
\affiliation{Trottier Space Institute at McGill, 3550 rue University, Montr\'eal, QC H3A 2A7, Canada}
\affiliation{Department of Earth and Planetary Sciences, McGill University, 3450 rue University, Montr\'eal, QC H3A OE8, Canada}


\begin{abstract}

Warm sub-Neptunes are an interesting class of exoplanets whose atmospheric chemistry can be well-studied with the James Webb Space Telescope (JWST).  Recent observations with JWST of such planets have clarified some issues, but have also raised new questions.  GJ 3470 b is a prominent example of a warm sub-Neptune. 
In this paper, we report on the analysis of its emission spectrum, obtained with NIRSpec G395H on JWST.  We do not detect an eclipse in our JWST data.  After calculating orbital parameters based on new TESS data of the system and confirming that we did not miss the eclipse due to the timing of our JWST observations, we set a 2$\sigma$ upper limit of 600 K on the blackbody temperature based on the null detection. We also analyze archival data at both 3.6 and 4.5 $\micron$ from the IRAC instrument on the Spitzer Space Telescope independently, and find that planetary emission may be weaker than previously reported.  Based on these findings and comparisons to similar planets, we discuss the potential characteristics of GJ 3470 b's atmosphere, such as the presence of aerosols --- and what that may mean for the atmospheres of other warm sub-Neptunes. 

\end{abstract}


\section{Introduction}
Due to its unprecedented sensitivity, wavelength range, and spectral resolution, the James Webb Space Telescope (JWST) has been used extensively to explore transiting exoplanet atmospheres, from giant planets hotter than the coolest stars \citep[e.g.][]{Coulombe2023BroadbandThermalEmission} to smaller water-rich worlds \citep[e.g.][]{Piaulet-Ghorayeb2024JWSTNIRISSReveals} --- and everything in between.  But one target population JWST is uniquely suited for is transiting, warm, sub-Neptunes.  While data from facilities like the Hubble Space Telescope (HST) exist for a few, mostly giant planets, JWST has improved our understanding of atmospheres of lower-mass planets. In particular, the sensitivity of JWST has allowed us to obtain and analyze the emission spectra of warm sub-Neptunes such as GJ 436 b \citep{Mukherjee2025JWSTPanchromaticThermal} and GJ 1214 b \citep{Kempton2023ReflectiveMetalrichAtmosphere,Malsky2025CloudsHazesGJ}.

GJ-3470 b is a sub-Neptune transiting  an M dwarf host.  The planet was discovered by \citet{BonfilsHotUranusTransiting2012} with HARPS radial velocities (RVs), and followed up with TRAPPIST to show that the planet was also transiting. It was immediately identified as an excellent target for atmospheric characterization.

The planet has been observed in transmission by a number of instruments, including HST \citep{EhrenreichNearinfraredTransmissionSpectrum2014, BennekeSubNeptuneExoplanetLowmetallicity2019}, Spitzer \citep{DemorySpitzerObservationsGJ2013}, and CARMENES \citep{DashConstraintsAtmosphericWater2024}.  These observations have revealed a muted, but not entirely featureless spectrum with detections of species like H$_2$O.  Rayleigh scattering has also been detected \citep[e.g.][]{Nascimbeni2013BlueSkyGJ3470b, DragomirRayleighScatteringAtmosphere2015, ChenGTCExoplanetTransit2017}.
\citet{NinanEvidenceHe108302020} and \citet{PalleHeUpperAtmosphere2020} found He I absorption in the transmission spectrum using HPF and CARMENES, respectively. Recently, \citet{beattySulfurDioxideOther2024} analyzed the transmission spectrum using JWST/NIRCam, detecting numerous species besides H$_2$O, including CH$_4$, CO, and SO$_2$. Their retrieval also requires GJ 3470 b to harbor clouds to match the transmission spectrum, which agrees with \citet{BennekeSubNeptuneExoplanetLowmetallicity2019}.

The planet has also been observed in emission.  \citet{BennekeSubNeptuneExoplanetLowmetallicity2019} reported a detection of the planetary eclipse in the 3.6 \micron\  band at a level of 110 $\pm$ 40 ppm by coadding 10 separate Spitzer eclipses; no eclipse was detected at 4.5 \micron.  The eclipse was offset in time from that of a circular orbit, indicating an eccentric orbit.  This timing offset was supported by radial velocity observations of GJ 3470 b by \citet{StefanssonWarmNeptuneGJ2022}.

With similar properties to well-characterized planets like GJ1214 b or GJ 436 b, GJ 3470 b is an ideal comparative target.
 While clouds exist in all three systems, transmission spectra had indicated that GJ 3470 b might be less cloudy than GJ 1214 b or GJ 436 b.  In emission, recent JWST studies show that GJ 436 b and GJ 1214 b both have cool daysides, with observed dayside temperatures comparable to or lower than their calculated equilibrium temperatures  \citep{Kempton2023ReflectiveMetalrichAtmosphere, Mukherjee2025JWSTPanchromaticThermal, Malsky2025CloudsHazesGJ}.  However, given the limited sample size, it remains unclear whether this represents a real trend and, if so, what physical mechanisms may be driving it.

In this paper, we present observations of GJ 3470 b during eclipse taken with JWST/NIRSpec G395H.  Despite confirming that the timing of observations matches the predicted eclipse timing, we do not detect an eclipse, indicating that the planet likely has a cooler than expected day side.   We then compare our data to exoplanet atmosphere forward models, and discuss how GJ 3470 b fits in the context of other warm sub-Neptunes.

\begin{deluxetable}{llrrrrl}
\tablecaption{Relevant system and planet parameters for GJ 3470b from prior observations.  Sources: [1] \citet{beattySulfurDioxideOther2024}; [2]   \citet{PalleHeUpperAtmosphere2020}; [3] \citet{StefanssonWarmNeptuneGJ2022}; [4] \citet{ClaretLimbGravitydarkeningCoefficients2017} \label{tab:system_parameters}}
\tablehead{%
    \colhead{Parameter} & \colhead{value}  & \colhead{source} }
\startdata
\sidehead{\textit{Stellar Properties}}
 R$_*$ (R$_\odot$)       & 0.50$\pm$ 0.01            & [1]   \\
 M$_*$   (M$_\odot$ )     & 0.44$\pm$ 0.04          &  [1]   \\
 T$\mathrm{_{eff}}$  (K)      & 3725$\pm$  54           &  [2]  \\
TESS linear limb darkening             & 0.3569                                                   & [4]   \\
TESS quadratic limb darkening                & 0.3063                         & [4]  \\
 \sidehead{\textit{Planet Properties}}
 T$_{\mathrm{eq}}$  (K)      & 733$\pm$ 23           & [2]  \\
P (days)  &3.33666001$\pm$ 0.00000014 & [1] \\
a/R$_*$ & 14.05 $\pm$ 0.35 & [1] \\
 e        & 0.125     $\pm$  0.001                  &[3] \\
 $\omega$ (degrees)      & -83.4$\pm$ 1.7        & [3] \\
$R_p/R_*$ in F322W2 bandbass & 0.07746$\pm$ 0.00015             & [1]  \\
$R_p/R_*$ in F444W bandbass  & 0.0767$\pm$ 0.00014     & [1]  \\
\enddata
\end{deluxetable}
\section{TESS Light Curve Fitting} \label{sec:TESS_data}

As there were concurrent TESS observations, we first used the TESS observations of GJ 3470b to measure the transit times and thus constrain the eclipse timing. 
TESS observed the target in five Sectors\footnote{The TESS light curves for GJ 3470 are available at \dataset[doi:10.17909/pax5-8717]{\doi{doi:10.17909/pax5-8717}}}: Sectors 44 -- 46 (2021 Oct 12 to 2022 Dec 30) and Sectors 71 -- 72 (2023 Oct 16 to 2023 Dec 07). We use the Data Validation Timeseries light curves because they have less scatter in their out-of-transit (OoT) baseline. We followed the same procedure as in \citet{Ridden-HarperTESSObservationsHot2020,TurnerDecayingOrbitHot2021,TurnerCharacterizingWASP4System2022} to model the light curves and determine the transit ephemeris.

To update the planetary parameters and orbital ephemeris, the GJ 3470b TESS transits were modeled with the EXOplanet MOdeling Package (\texttt{EXOMOP}; \citealt{PearsonPhotometricObservationHATP16b2014,TurnerInvestigatingPhysicalProperties2017})\footnote{\texttt{EXOMOPv7.0}; \href{https://github.com/astrojake/EXOMOP}{https://github.com/astrojake/EXOMOP} }. \texttt{EXOMOP} creates a model transit using the analytic equations of \cite{MandelAnalyticLightCurves2002} 
and uses a Differential Evolution Markov Chain Monte Carlo (DE-MCMC; \citealt{EastmanEXOFASTFastExoplanetary2013}) to sample the the posterior of the model parameters. To account for red noise, \texttt{EXOMOP} uses three different complementary methods (residual permutation, time-averaging, and wavelet). Each TESS transit was modeled with \texttt{EXOMOP} independently with 20$^{6}$ \added{(6.4$\times 10^7$)} links and 20 chains for the DE-MCMC model. The Gelman-Rubin statistic (\citealt{GelmanInferenceIterativeSimulation1992}) is used to ensure chain convergence (\citealt{FordImprovingEfficiencyMarkov2006}). We performed our modeling for two scenarios: one where the eccentricity ($e$) and the argument of pericenter ($\omega$) are both zero and the other where $e$=0.125 and $\omega$=-83.4$^{\circ}$ \citep{StefanssonWarmNeptuneGJ2022}. The scaled semi-major axis ($a/R_{*}$), planet-to-star radius ($R_{p }/R_{*}$), mid-transit time ($t_{c}$), and inclination ($i$) are set as free parameters for every transit. We fit each transit independently primarily to derive an individual mid-transit time for every epoch, which is required to update the ephemeris and search for transit timing variations. The linear and quadratic limb darkening coefficients and $e$ and $\omega$ are fixed during the analysis. The linear and quadratic limb darkening coefficients are taken from \citet{ClaretLimbGravitydarkeningCoefficients2017} and are set to 0.3569 and 0.3063, respectively. The light curve of GJ 3470b was phase-folded at each derived mid-transit time and modeled with \texttt{EXOMOP} to derive posterior distribution on the fitted planetary and orbital parameters. 

The updated transit ephemeris and planetary parameters ($a/R_{*}$, $R_{p }/R_{*}$, $i$, and transit duration) for both scenarios can be found in Table \ref{tab:parameters_from_TESS}. Our results are insensitive to the priors used. The individual TESS mid-transit times can be found in the Appendix in Table \ref{tb:TESS_mid_combined}. The difference in the mid-transit times derived between $e$=0 and $e\!\neq$0 cases is on average 0.7 seconds. This difference is negligible and well within 1$\sigma$ as the average derived error on $t_{c}$ is $\sim$69 seconds. We updated the ephemeris and derived a new period ($P$) and mid-transit (t$_{c}$[0]) using the procedure outlined in \citet{Ridden-HarperTESSObservationsHot2020,TurnerCharacterizingWASP4System2022}. We do not find any TTVs in the data (Appendix \ref{app:TESS}). Between the two scenarios, the ephemeris, $R_{p }/R_{*}$, and $i$ are well within 1$\sigma$ but the $a/R_{*}$ and transit duration differ by 3.5 $\sigma$ and 2.3 $\sigma$, respectively. These results are as expected since $a/R_{*}$ and transit duration most directly affected by the eccentricity correction factor \citep{Kipping2008}.

\section{IR Data and Reductions}

\subsection{Spitzer Observations}
\label{sec:spitzerdata}

Spitzer's InfraRed Array Camera (IRAC) observed 20 photometric eclipses of GJ 3470 b: 10 eclipses at 3.6 $\mu$m and 10 eclipses at 4.5 $\mu$m in 2014 and 2015 (PI: Knutson, PID: 10054), previously reported in \cite{BennekeSubNeptuneExoplanetLowmetallicity2019}.
Here, we have independently re-reduced the data using the Photometry for Orbits, Eclipses, and Transits (POET) pipeline \citep[e.g.,][]{BlecicEtal2013apjWASP14b, HardyEtal2017apjHATP13b, ChallenerEtal2021psjSystematics, ChallenerEtal2022psjWASP34b} for comparison.

We begin with Basic Calibrated Data files processed through the Spitzer pipeline version S19.2.0.
Then, we mask any permanently bad pixels and perform twice-iterated 4$\sigma$ bad-pixel rejection on pixel columns in 64-frame chunks.
Next, we fit a 2D Gaussian function with a constant background level to each image to determine the precise sub-pixel location of the star on the detector.
We then perform aperture photometry using circular apertures with both constant radii of [2.0, 2.1, 2.2, 2.3, 2.4, 2.5, 2.7, 2.8, 2.9, 3.0, 3.5, 4.0, 4.5, 5.0] pixels, and variable aperture radii following \cite{LewisEtal2013apjHATP2b} with scaling factors of [0.7, 0.8, 0.9, 1.0, 1.1, 1.2, 1.3].
We determine the background level of each frame by taking the average flux level of an annulus with radii of 7 and 15 pixels centered on the star.
This produces the light curves that we model in Section \ref{sec:spitzerfit}.

\subsection{JWST Observations }\label{sec:JWST_data}

The eclipse of GJ 3470b was observed with JWST/NIRSpec using the G395H/F290LP grating/filter on 4 November 2023 using the Bright Object Time Series observing mode, available at \dataset[doi: 10.17909/t9vy-pm47]{http://dx.doi.org/10.17909/t9vy-pm47}. The target was part of NIRISS Exploration of the Atmospheric diversity of Transiting exoplanets (NEAT), a NIRISS GTO program (PID 1201) with David Lafreniere as PI. The G395H/F290LP configuration projects the trace onto two detectors; NRS1  covers $\sim$2.9 to 3.7 $\mu$m, and NRS2  covers $\sim$3.9 to 5.1 $\mu$m.  Our observations started at 07:52 and ended at 12:29 UTC.  The SUB2048 subarray was used along  the detector readout pattern NRSRAPID.  There were 10 groups per integration for 1675 total integrations.  Each integration was 9.9 s, including  a 0.9 s detector reset.

We used three separate pipelines for data reduction and light curve fitting: Eureka \citep{BellEurekaEndtoEndPipeline2022}, Juniper \citep[e.g.][]{MacDonald2026AerosolsHydrocarbonsAtmosphere}, and Tswift \citep[e.g.][]{Fu2022WaterEscapingHelium, Bello-Arufe2026MethaneTemperateExoSaturn}.

We used \texttt{Eureka!} version 0.10 and the JWST pipeline version 1.11.4.  We ran stage 1 \texttt{Eureka!} pipeline, which is a wrapper for stage 1 of the JWST pipeline.  We include a correction for 1/f noise at the group stage, choosing the background as pixels at least 16 pixels from the center of the trace.  As with other reductions \citep[e.g.][]{May2023DoubleTroubleTwo}, we skip the jump detection step, which added noise.  In stage 2, we skip the flat fielding and photom steps.

In stage 3 of \texttt{Eureka!}, we remove the background and extract the spectrum using optimal extraction\added{, based on  \citet{HorneOptimalExtractionAlgorithm1986}. Our procedure differs from \citet{HorneOptimalExtractionAlgorithm1986} in that we define the aperture width, instead of calculating it}. The background level is defined only with pixels more than 10 pixels from the center of the trace; we excluded pixels that were outliers by more than 10$\sigma$ in the time direction or 2.5$\sigma$ in the spatial (y) direction\added{, similar to \citet{May2023DoubleTroubleTwo}}.  For defining the aperture, we constructed a median frame, excluding pixels that were outliers at the 10$\sigma$ level.  We can choose the width of the extracted trace based on which gives the least point-to-point scatter; we found that an aperture half-width of 2 pixels worked well for this data.

\begin{figure*}[ht!]
\centering
\includegraphics[width=0.98\textwidth]{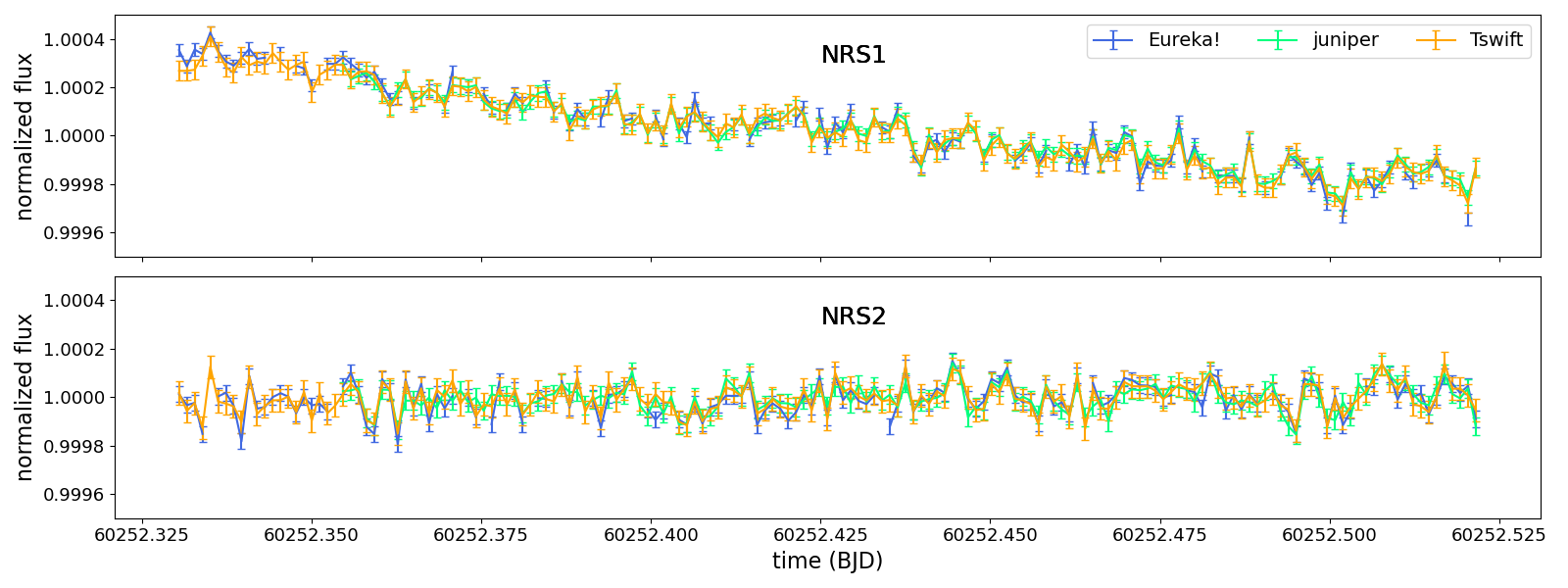}
\caption{The white light curves for NRS1 (top) and NRS2 (bottom) for all three reductions, binned with 10 points per bin.  The differences between reductions are smaller than both the individual error bars as well as the variability in the light curve.  There is no clear eclipse signal in any of the three reductions. \label{fig:white_lcs_binned}}
\end{figure*}

For Tswift reduction, we started with the \texttt{uncal.fits} files and used the default JWST stage1 pipeline to produce the \texttt{darkcurrentstep.fits} files. Then we masked out the spectral trace and performed column-by-column 1/f subtraction at the group level using the column median. Next, we used the default JWST pipeline to obtain the \texttt{rampfitstep.fits} files. Then we cleaned the bad pixels from each frame  by comparing each frame to the median frame over entire exposure to flag all the outlier pixels; the bad pixels are then set to the median frame pixel values.
We extracted the spectral trace using a 7-pixel wide aperture. By summing all columns, we produced the white light curve for NRS1 and NRS2 as shown in figure \ref{fig:white_lcs_binned}. No visible eclipse can be identified in either the NRS1 or NRS2 white light curve.

We also process our observations with Juniper, a modular pipeline for JWST NIRSpec observations which has been previously used for analysis of transiting hot Jupiters \citep{MacDonald2026AerosolsHydrocarbonsAtmosphere}. Juniper contains a wrapper for JWST pipeline version 1.15.1, from which we used Stages 1 and 2. We started our processing from the uncal.fits files available from MAST. We execute all steps of JWST Stage 1 except for jump detection which has been seen to increase scatter when using earlier builds of the JWST pipeline \citep[e.g.,][]{Evie2023Natur.614..649J}, handling cosmic ray corrections in a later custom stage. We additionally treat sky background and 1/f noise through group-level background subtraction performed prior to the ramp fitting step of Stage 1, shown in previous work to significantly decrease scatter of the extracted light curves \citep{MacDonald2026AerosolsHydrocarbonsAtmosphere}. We exclude from our background region any part of the detector within 9 pixels above or below the trace, and subtract the median value of each column excluding the masked region. We then execute the Assign WCS, Source Type Determination, Wavelength Correction, and Extract 2D steps of JWST Stage 2 to calibrate the wavelength solution of the array, leaving all other steps disabled.

We then ran Juniper Stage 3 which uses custom processes to reject cosmic rays at the 10$\sigma$ level \citep{Evie2023Natur.614..649J}, mask hot pixels flagged by Laplacian Edge Detection \citep{vanDokkum2001CosmicRayRejectionLaplacian}, remove residual background signal, and track displacements of the trace across the detector as well as changes in the trace cross-dispersion width. We used Juniper Stage 4 to extract the 1D spectral timeseries using the optimal weighting method of \citet{HorneOptimalExtractionAlgorithm1986}. Our extraction aperture was centered on the trace including two rows above and below. The first 200 integrations of the exposure were dropped to minimize contributions from the settling ramp \citep{AldersonEarlyReleaseScience2023}. We then extracted our broad-band and spectral light curves consistent with the procedure used by the other pipelines presented here.

The light curves of the three reductions are  within the 1$\sigma$ uncertainty of each other, as shown in Figure \ref{fig:white_lcs_binned}. \added{The noise per integration levels were comparable to what we expected  based on the JWST ETC.} Most notably, in none of the three reductions is an eclipse clearly visible in the data.


\begin{figure}[h!]
\centering
\includegraphics[width=0.48\textwidth]{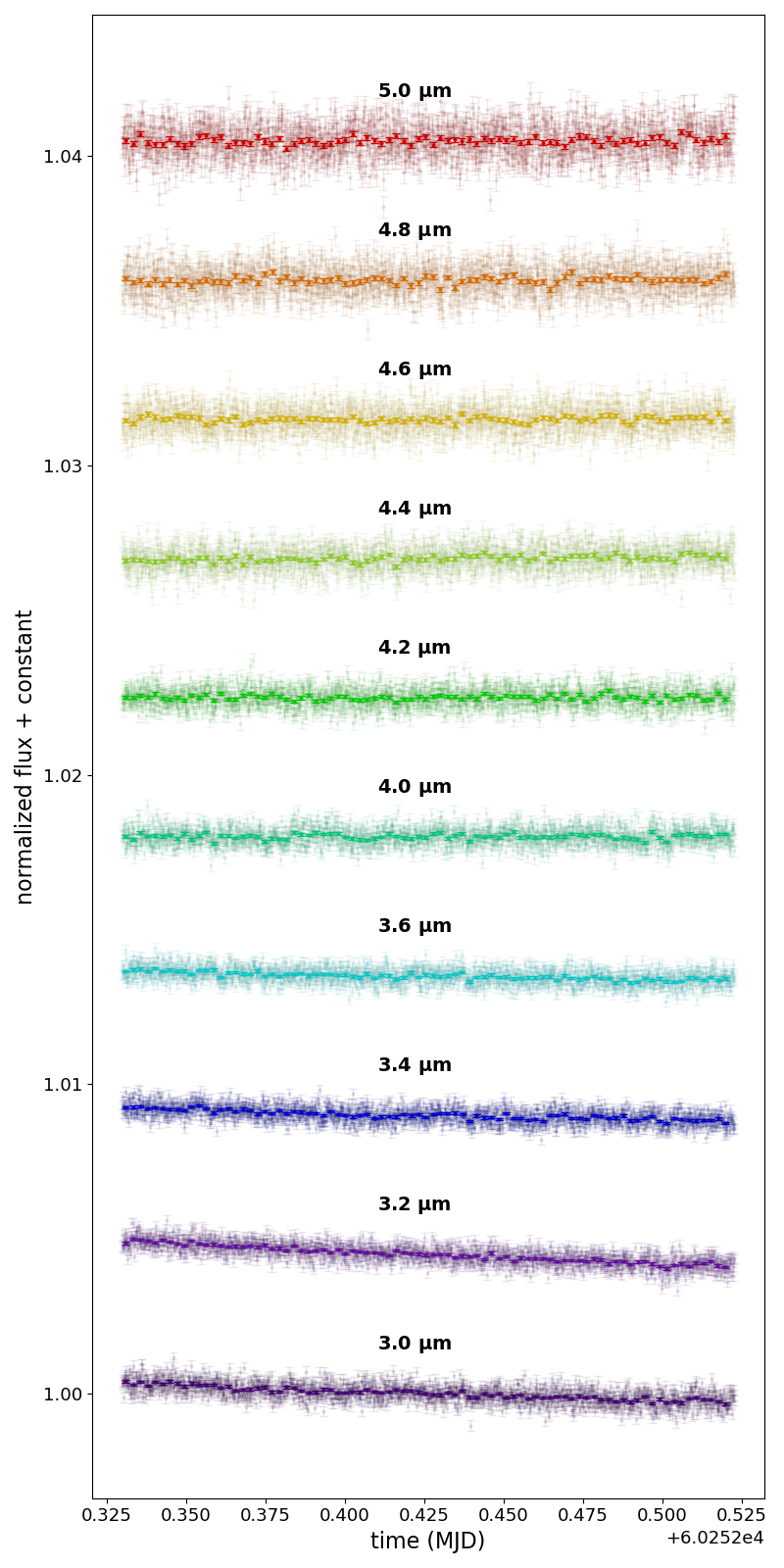}
\caption{Light curves for each of the wavelength bins for the \texttt{Eureka!} reduction. The darker color is the binned version of each light curve.\label{fig:chromatic_lcs}}
\end{figure}

We broke the data down into bins 0.2 $\mu$m wide to create 10 separate light curves, 4 for NRS1 and 6 for NRS2.  The \texttt{Eureka!} version of those light curves are plotted in Figure \ref{fig:chromatic_lcs}.  Again, no eclipse is visible in any of the light curves.

\section{IR Light Curve Fitting}
As described in detail in Section \ref{sec:JWST_data}, our analysis showed no visible eclipse in our observations.  Therefore, starting with the light curve fitting, we had to adjust our methods from those typically used to analyze eclipse spectroscopy.

\subsection{Spitzer Light Curve Fitting}
\label{sec:spitzerfit}

As with the Spitzer data reduction, we perform light-curve fitting using POET.
We use a \cite{MandelAnalyticLightCurves2002} eclipse model, $E(t)$ to fit for the planetary signal.
We also simultaneously fit for IRAC's two well-documented systematic effects: a non-flat baseline ``ramp'' and sub-pixel sensitivity variations, which create a correlation between observed flux and the exact position of the star on the detector.

For the ramp, we use an exponential plus linear or linear function of time $t$, $R(t)$, for 3.6 $\mu$m and 4.5 $\mu$m, respectively, defined as

\begin{align}
    R(t) &= 1 + r_0 t  + r_1 \exp(-t / r_2),\\
    R(t) &= 1 + r_0 t.
\end{align}

\noindent
For the sub-pixel sensitivity systematic, we use BiLinearly Interpolated Subpixel Sensitivity \citep[BLISS, ][]{StevensonEtal2012apjBLISS} mapping.
In brief, BLISS mapping grids the pixels into sub-pixels and assigns sensitivity values to each sub-pixel by assuming that all uncorrected flux variation is due to sensitivity variations, thereby introducing no additional free parameters.
The complete model is

\begin{equation}
    F(t) = F_s E(t) M(x,y) R(t),
\end{equation}

\noindent
where $F_s$ is the stellar flux and $M(x,y)$ is the BLISS map, which depends on sub-pixel position $(x,y)$.
In total, the model has six free parameters: $F_s$, eclipse depth, eclipse midpoint, $r_0$, $r_1$, and $r_2$.
Due to the weak eclipse signals, we fix the eclipse duration to 0.021123 orbital phase and the eclipse ingress/egress durations to 0.0014699 orbital phase based on TESS observations (see Section \ref{sec:TESS_timing}). 

We fit the data and explore parameter uncertainties using the Markov-chain Monte Carlo (MCMC) package \texttt{MC3} \citep{CubillosEtal2017ajMC3}, using $10^6$ iterations across six chains.
To reduce the influence of the ramp systematic, we remove the first 30 minutes of each observation.
Then we fit each eclipse observation separately, using all the photometry aperture sizes listed in Section \ref{sec:spitzerdata}.
For each aperture, we compute a ``binned-$\sigma$'' $\chi^2$ \citep{DemingEtal2015apjPLD} and take the lowest value as our preferred reduction method, thereby minimizing noise across all timescales.

Finally, we use our noise-minimized photometry to perform a joint fit to all 20 eclipses.
We share one parameter for eclipse midpoint across all eclipses, one eclipse-depth parameter across all $3.6\ \mu$m eclipses, and one eclipse-depth parameter across all $4.5\ \mu$m eclipses.
Each eclipse has individual $F_s$ and ramp parameters.
With this joint fit, we find a 3.6 $\mu$m eclipse depth of $53 \pm 55$ ppm and a 4.5 $\mu$m eclipse depth of $14 \pm 31$ ppm.
\cite{BennekeSubNeptuneExoplanetLowmetallicity2019} reported a 3.6 \micron\ eclipse depth of $115^{+27}_{-26}$ ppm and a 4.5 \micron\ eclipse depth of $3 \pm 22$ ppm.
While our eclipse depth are consistent with \cite{BennekeSubNeptuneExoplanetLowmetallicity2019} at $\leq1\sigma$, our reanalysis shows a weaker eclipse at 3.6 $\mu$m consistent with non-detection.
This discrepancy could be due to a number of differences in our data reduction and light-curve modeling approaches.
Most significantly, we used BLISS mapping while \cite{BennekeSubNeptuneExoplanetLowmetallicity2019} used Pixel-Level Decorrelation \citep{DemingEtal2015apjPLD} to correct for sub-pixel sensitivity variations. 
Both methods have proven accurate on numerous Spitzer IRAC data sets, including a data challenge \citep{IngallsEtal2016ajSpitzerDataChallenge}, but this does not rule out potential differences in results, especially when the eclipse signal is so weak in individual observations.
Like \cite{BennekeSubNeptuneExoplanetLowmetallicity2019}, we see a large variation in eclipse depth of the individual 3.6 $\mu$m observations, which highlights the challenge of correcting the intrapixel sensitivity variations at this wavelength (see Appendix \ref{app:spitzer}).
Ultimately, our reanalysis suggests that the 3.6 $\mu$m eclipse depth uncertainty could have been underestimated in the past, and the planetary emission may be lower than previously thought.

\subsection{Confirming Eclipse Timing}

\subsubsection{Confirmation of the Transit Timing}\label{sec:TESS_timing}
The transit timing of GJ 3470 b was calculated from the TESS data (Section \ref{sec:TESS_data}). Sector 71 overlaps with the JWST observations. Therefore, we have strong constraints on the transit timing before and after the eclipse. In one case, we assumed an eccentricity of 0.  In the other case, we use the eccentricity and angle of periastron as derived from RV observations. RV observations are often more sensitive to orbital parameters such as eccentricity and angle of periastron\added{ than transit fitting}.  The results of our light curve fitting for the TESS data is found in Table \ref{tab:parameters_from_TESS}. 

\begin{deluxetable*}{llrrrc}
\tablecaption{The orbital parameters of GJ 3470b measured from the TESS observations\label{tab:parameters_from_TESS}.  Sources: [1] \citet{beattySulfurDioxideOther2024}, [2] \citet{BiddleWarmIceGiant2014}}
\tablehead{%
    \colhead{Parameter} & \colhead{symbol} & \colhead{value}    & \colhead{prior}    & \colhead{source for prior} }
\startdata
\sidehead{\textbf{assuming \textit{e}=0.125,} $\mathbf{\boldsymbol{\omega}=-83.4^\circ}$}
planet orbital period (days)                           & P               & 3.33665224$\pm$ 0.00000094           & $\mathcal{N}$(3.33666001, 0.00000014)                & 1      \\
transit midpoint (BJD$_{TDB}$)                        & T$_c$            & 2456340.72599$\pm$ 0.00098              & $\mathcal{N}$(2459884.250655, 0.000015)                  & 1      \\
scaled semi-major axis                                 & a/R$_*$          & 16.61$\pm$ 0.25                 & $\mathcal{N}$(14.05, 0.35)                      & 1      \\
inclination (degrees)                                   & i               & 89.99$\pm$ 0.45                 & $\mathcal{N}$(88.7, 0.1)                       & 1      \\
transit duration (minutes)                             &                 & 111.54$\pm$ 0.12                                   &                           &                           \\
scaled planet radius in TESS bandbass                  & R$_p$/R$_*$       & 0.07479$\pm$ 0.0003               & $\mathcal{N}$(0.07642,0.00037)                   & 2      \\
 \hline
\sidehead{\textbf{assuming \textit{e}=0}}
planet orbital period (days)                           & P               & 3.33665214$\pm$ 0.00000093           & $\mathcal{N}$(3.33666001, 0.00000014)                & 1      \\
transit midpoint (BJD$_{TDB}$)                        & T$_c$            & 2456340.72610$\pm$ 0.00097              & $\mathcal{N}$(2459884.250655 , 0.000015)                  & 1      \\
scaled semi-major axis                                 & a/R$_*$          & 14.60$\pm$ 0.32                 & $\mathcal{N}$(14.05,  0.35)                      & 1      \\
inclination (degrees)                                   & i               & 89.99$\pm$ 0.72                 & $\mathcal{N}$(88.7, 0.1)                       & 1      \\
transit duration (minutes)                             &                 & 110.97$\pm$ 0.12                 &                      &                                                  \\
scaled planet radius in TESS bandbass                  & R$_p$/R$_*$       & 0.07507$\pm$ 0.00036              & $\mathcal{N}$(0.07642, 0.00037)                   & 2  
\enddata
\end{deluxetable*}

\subsubsection{Monte Carlo Sampling of the Eclipse Timing}
\begin{figure}[ht!]
\centering
\includegraphics[width=0.48\textwidth]{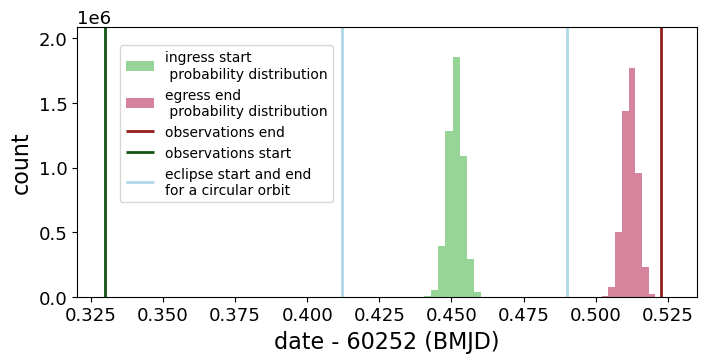}
\caption{The timing of our observations, along with the distribution of ingress start times and egress end times from our 5,000,000 draws for our Monte Carlo simulation.  \label{fig:observation_timings}}
\end{figure}

\begin{figure}[ht!]
\centering
\includegraphics[width=0.48\textwidth]{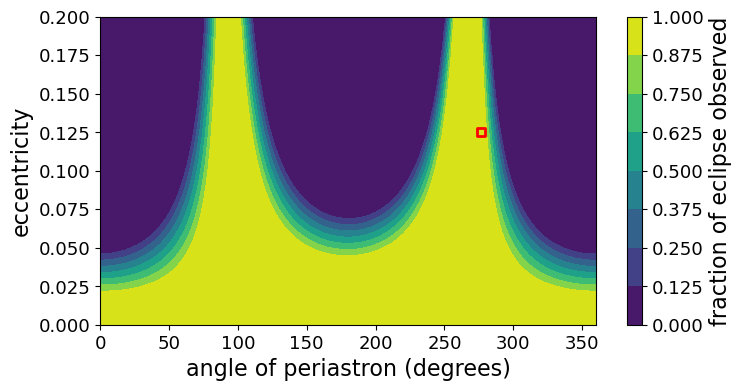}
\caption{The fraction of the eclipse observed with our JWST observations assuming the transit mid-point and period from the TESS data.  If there is a circular or near-circular orbit, we observed the entirety of the eclipse.  If the eccentricity and angle of periastron are exactly that from the RV analysis (marked by the red square), we also observed the entire eclipse.  \label{fig:fraction_of_eclipse}}
\end{figure}

Using the results from the transit timing as described in Section \ref{sec:TESS_timing}, we had two sets of full orbital parameters for the system. If the orbit is circular, the timing is extremely well constrained given the small uncertainties in transit timing mid-point and period.  We calculate an uncertainty of 83 seconds on the eclipse timing, and the predicted timing would put the eclipse well within our observations (Figure \ref{fig:observation_timings}).  We thus would observe the entire eclipse  (Figure \ref{fig:fraction_of_eclipse}).   If, however, we allow for the orbit to have a non-zero eccentricity, the timing of the eclipse depends on the specific eccentricity and angle of periastron.  If we assume the parameters are exactly those from \citet{StefanssonWarmNeptuneGJ2022}, we would observe the entire eclipse, as indicated by the red square in Figure \ref{fig:fraction_of_eclipse}.  However,  considering there is some uncertainty in those measurements, then there could be a chance we missed the eclipse with our observations.  

Some of the orbital parameters from the RVs, such as eccentricity, had not insubstantial uncertainties (Table \ref{tab:system_parameters}).  This is typical for RV data, because while it has generally been more sensitive to eccentricity or angle of periastron than transit fitting is, eccentricity (and similarly, angle of periastron) can still be hard to measure precisely.    To incorporate those uncertainties and calculate the odds of us missing the eclipse, we created a Monte Carlo sampling of all the relevant orbital parameters  with their uncertainties to calculate the uncertainty on the timing of the eclipse.  Along with transit midpoint and orbital period, since eccentricity and angle of periastron are correlated, we performed the analysis using \textit{e}cos\textit{$\omega$} and \textit{e}sin\textit{$\omega$} and their associated uncertainties, as calculated by  \citet{StefanssonWarmNeptuneGJ2022}.  We performed 5 million simulations, assuming a normal distribution centered around the best-fit value for each parameter with the width of the distribution corresponding to the 1$\sigma$ uncertainty. In all of our simulated eclipse timings, the observations cover the entire eclipse, as shown in Figure \ref{fig:observation_timings}.  Thus, for the remainder of this paper, our analysis was performed with the assumption that our observations fully captured the entirety of the eclipse.

\subsection{Red Noise in JWST Spectrum}
There was a non-negligible amount of ``red'' noise in the light curves at wavelengths between 3.0 and 4.0 microns; the red noise in the longer wavelength light curves as well as the NRS2 white light curve was insignificant.  This largely showed up at timescales greater than 2-3 minutes.  To determine the source of this noise, we attempted to correlate the flux observed with other variables both instrumental and astronomical.  For both the \texttt{Eureka!} and Juniper pipelines, there appeared to be a weak correlation between the spatial position (y-position) of the trace on the detector and the flux.  While we tried other variables, such as x-position or trace width, no other variables displayed correlations. 

We also tried correlating the JWST light curves with the simultaneous TESS light curves to see if the noise was astrophysical.  We binned the JWST data to the time sampling of the 20 second cadence TESS data, which should be able to probe the timescales at which the noise is seen.  We then cross-correlated the two data sets.  However, the cross-correlation function showed no indications of any correlation between the two, indicating that the noise was either not astrophysical or at a level or wavelength not captured by TESS.

\subsection{Eclipse Fitting}
We continued our three independent analyses through the light curve fitting stage.  Because there is no visible eclipse seen in the light curves, we cannot fit for the timing of the eclipse with these light curves.  Instead, for all three reductions, we used two fixed orbital solutions, one with a zero eccentricity and one with a non-zero eccentricity.  The transit mid-point time and the orbital period were determined from the TESS observations as described in Section \ref{sec:TESS_timing}.  The eclipse timing was then calculated based on what it would be given either an eccentricity that equaled 0, as postulated by \citet{beattySulfurDioxideOther2024}, or an eccentricity equal to the value found by RVs (Table \ref{tab:system_parameters}) along with its corresponding angle of periastron.  In both cases, fixing the orbit of the planet means that the timing and duration of the eclipse were fixed, and the only free variables were the depth of the eclipse and any systematics.  For all light curve fits, we allowed the fitted eclipse depth to be negative despite not being physically meaningful so that we could properly sample the mean of the posterior distribution.

For the data from \texttt{Eureka!}, we continued with stage 5 of the pipeline.  We first fit all the light curves with a batman \citep{Kreidberg2015BatmanBAsicTransit} eclipse model and a linear systematics model. We include a term to inflate the uncertainties. We then compared this to allowing for other instrumental systematics; we found that the only additional parameter to have a significant effect was the position of the trace in the spatial direction (i.e. the y-position on the detector) for some of the light curves.  To be consistent, for our final fit, we fit all light curves with five free parameters: F$_p$/F$_*$, two parameters for the linear fit, the error inflation term, and the correlation of the y-position.  All fits were run with emcee \citep{Foreman-MackeyEmceeMCMCHammer2013} for 2000 steps with 200 walkers.

\begin{figure}[ht!]
\centering
\includegraphics[width=0.48\textwidth]{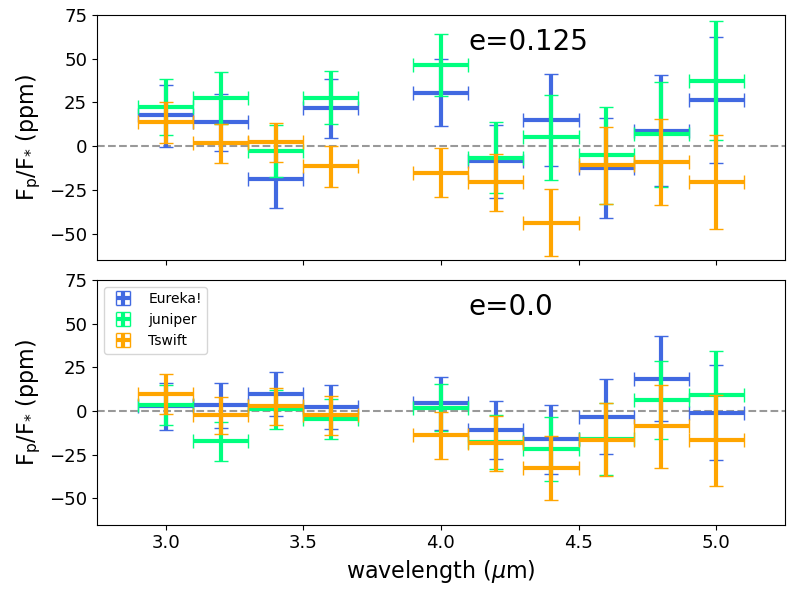}
\caption{The emission spectra generated for all three pipelines for both sets of fixed orbital parameters with e=0.125 on top and e=0 on the bottom. Both spectra appear featureless.  \label{fig:both_spec}}
\end{figure}

For Tswift reduction, we continued with the extracted light curves from earlier steps and fitted them with orbital parameters fixed to values in Table \ref{tab:parameters_from_TESS} using batman \citep{Kreidberg2015BatmanBAsicTransit} with a constant and a linear slope in time as systematics parameters. The resulting spectra are featureless, consistent with a flat line as shown in Figure \ref{fig:both_spec}.

We ran Juniper Stage 5 to fit our light curves using a linear least-squares fit to obtain initial estimates of the eclipse, followed by an MCMC fit to derive depth posteriors. While this Stage would typically be used to estimate the mid-eclipse time, no eclipse was detected in the broad-band light curves and so we fixed the mid-eclipse time as described above. Our fitted models combine a batman \citep{Kreidberg2015BatmanBAsicTransit} secondary eclipse model with a linear-in-time polynomial trend. We additionally tested a variety of systematics models detrending against the trace position and cross-dispersion width. Of these models, only the sub-pixel variations in cross-dispersion position were found to correlate with the extracted light curves. As stated above, we permitted our fits to use negative eclipse depths despite these values being unphysical. This choice was motivated by the fact that an eclipse non-detection would result in eclipse depth converging to the edge of the prior, thereby arbitrarily increasing precision of the measured eclipse depth beyond what is justified by the scatter in our data.

\begin{figure}[ht!]
\centering
\includegraphics[width=0.48\textwidth]{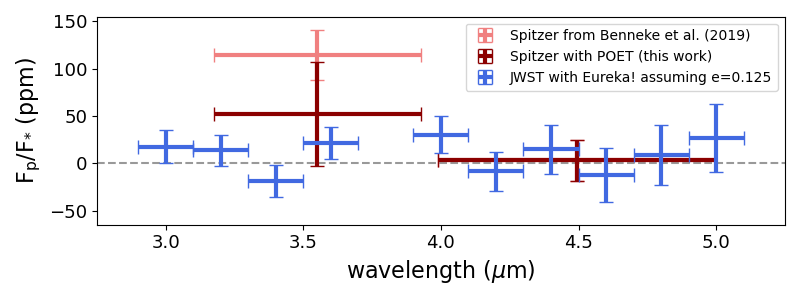}
\caption{The emission spectra generated for the \texttt{Eureka!} pipeline with e=0.125 in comparison to the data from Spitzer. The data from JWST is consistent with our updated reduction of the Spitzer data with POET.  \label{fig:spitzer_spec}}
\end{figure}

For all three pipelines, the emission spectra for the fixed orbital parameters appear featureless and close to an eclipse depth of 0 (Figure \ref{fig:both_spec}), consistent with our analysis of the data from Spitzer (Figure \ref{fig:spitzer_spec}).  This is also consistent with the lack of eclipse visible in the light curves.

\added{Since this only represents two possible orbital solutions, we also did six additional fits with the \texttt{Eureka!} light curves.  We held the length of the eclipse fixed to that from the circular orbit solution and only varied the midpoint. The seven eclipses sample the parameter space between the circular and elliptical orbital solutions with regards to eclipse midpoint time.   The data for those six plus the fit for the original circular orbit solution are shown in Appendix \ref{app:7runs}.  The results are consistent with those from the other orbital solutions, with no eclipse detected at any wavelength with any timing variation.}

\section{The Atmosphere of GJ 3470 b}\label{sec:atmosphere}
For parts of the analysis of the atmosphere of GJ 3470 b, we have to assume a distance between the star and the planet.  If the orbit is circular, the distance is a/R$_*$, 14.6.  If the orbit is elliptical, the distance varies as a function of orbital position.  At the time of the eclipse, the planet is near periastron, so it would be slightly closer at a distance of 14.3 R$_*$.  Fortunately, these two measurements overlap within uncertainties of each other (see Table \ref{tab:parameters_from_TESS}). We will use the value of 14.3  for this section. Using this distance, we assume an albedo of 0.0 to calculate the T$_\mathrm{eq}$ for the planet at the time of the eclipse of T$_\mathrm{eq}=696.5$ K \citep{Seager2010ExoplanetAtmospheresPhysical}.

\begin{figure}[ht!]
\centering
\includegraphics[width=0.48\textwidth]{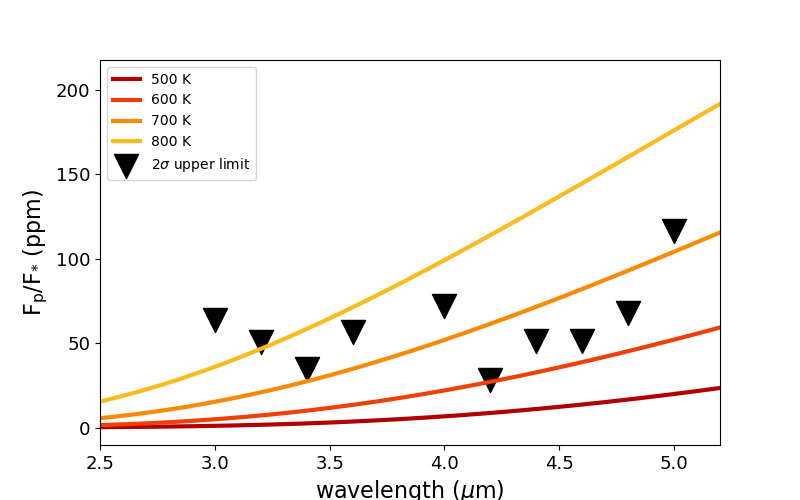}
\caption{Blackbody curves of different temperatures in comparison with our upper limit emission spectrum.   We find that all of our data is consistent with blackbodies $<$600 K. \label{fig:blackbodies}}
\end{figure}

Since we have no detections and see no eclipse, we found upper limits for the eclipse depths --- and therefore associated brightness temperatures --- by allowing the timing of the eclipse to vary.  We fit the eclipse with \texttt{Eureka!} at 7 different epochs evenly spaced between that of the circular eclipse and the end of our observations, i.e. spanning the eclipse timing center between that of the circular orbit and the best fit elliptical orbit. This accounts for uncertainties in the timing.  \added{The data from these seven fits is presented in Appendix \ref{app:7runs}.} 
We then took the 95th\%-ile eclipse depth from the MCMC  per wavelength bin as 2$\sigma$ upper limits for that wavelength bin.  For each bin, we took the highest of the 7 upper limits from the seven different fits as the final upper limit in eclipse depth for that bin.  Those results are plotted in Figure \ref{fig:blackbodies}.  We then compare our upper limit ``emission spectrum'' to blackbodies.   We find that all of our data seem to be consistent with blackbodies less than 600 K. 

\begin{figure}[ht!]
\centering
\includegraphics[width=0.48\textwidth]{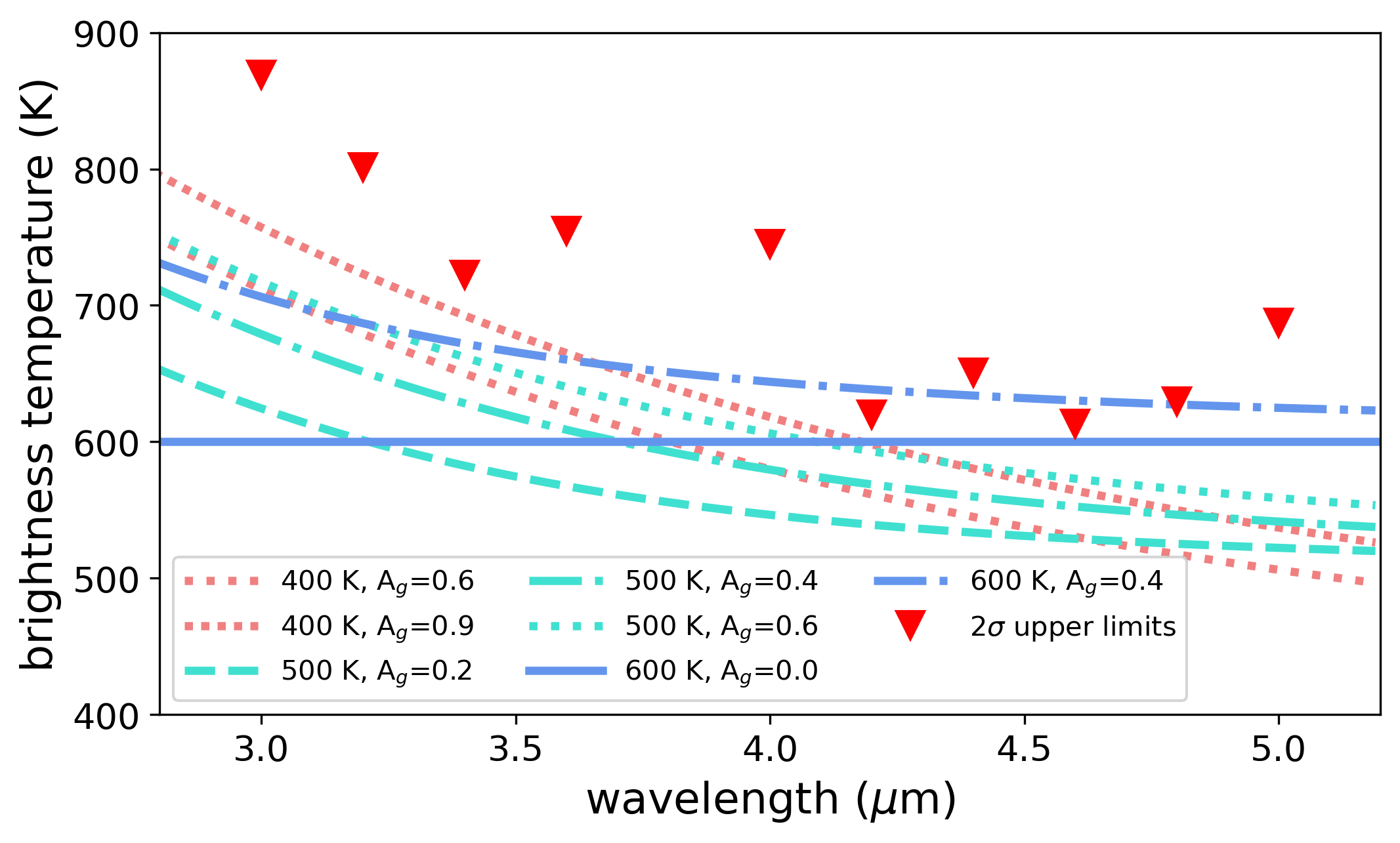}
\caption{Brightness temperatures upper limits, plotted with parametric functions representing the brightness temperature as a function of wavelength given a blackbody temperature and an albedo.  \label{fig:brightness_temp}}
\end{figure}

We also calculate the brightness temperature as a function of wavelength like in \citet{Gressier2025JWSTTSTDREAMSSupersolar}.  We  Monte Carlo sample the eclipse depths to convert them into temperatures.  All negative eclipse depths are converted to a temperature of 0.  We then take the 95th\%-ile of those temperatures to get our 2$\sigma$ upper limits in brightness temperature (Figure \ref{fig:brightness_temp}).  We compare those upper limits to a parametric model for brightness temperatures based on the geometric albedo and an underlying blackbody temperature, similar to that in \citet{Evans2013DeepBlueColor}.  Blackbody temperatures up to 600 K and a range of geometric albedos from 0.0 to 0.9 are consistent with the data.  Based on these limits on the brightness temperature of the dayside, we also estimate that the planet has a Bond albedo of $>$0.5.

\subsection{Forward Models}

Based on the null detection of the eclipse, we produce a variety of forward models, varying the atmospheric metallicity and cloud top pressure of GJ\,3470\,b's atmosphere to explore the range of atmospheric scenarios that are consistent with the observations. Thermal emission spectra of the planet are simulated using the SCARLET framework \citep{Benneke2012,Benneke_2013,benneke2015strictupperlimitscarbontooxygen,Benneke_2019,BennekeSubNeptuneExoplanetLowmetallicity2019}, taking as input the atmospheric metallicity, carbon-to-oxygen ratio, and absorbed energy to compute GJ\,3470\,b's thermal structure in a self-consistent manner. SCARLET then computes the disk-integrated planet-to-star flux ratio spectra, considering the opacities of H$_2$O \citep{Polyansky2018}, CH$_4$ \citep{Hargreaves2020}, CO \citep{Li2015}, CO$_2$ \citep{Yurchenko2020}, NH$_3$ \citep{Coles2019}, H$_2$S \citep{Azzam2016}, Na, and K \citep{Piskunov1995,Burrows2003}. We produce 12 models considering atmospheric metallicities of 1 and 100 times solar, cloud top pressures of 100\,bar (cloudless), 10\,mbar, and 0.1\,mbar, and Bond albedos of 0 and 0.5. We assume a solar C/O (0.55; \citealt{Asplund2009}), and compute the corresponding molecular abundances using fastchem2 \citep{Stock_2022}. The dayside's energy input is computed assuming full heat redistribution ($f=1$). We model the effect of the clouds by setting the thermal structure to an isotherm below the cloud top when computing the planet's thermal emission.

\begin{figure*}
\centering
\includegraphics[width=0.9\textwidth]{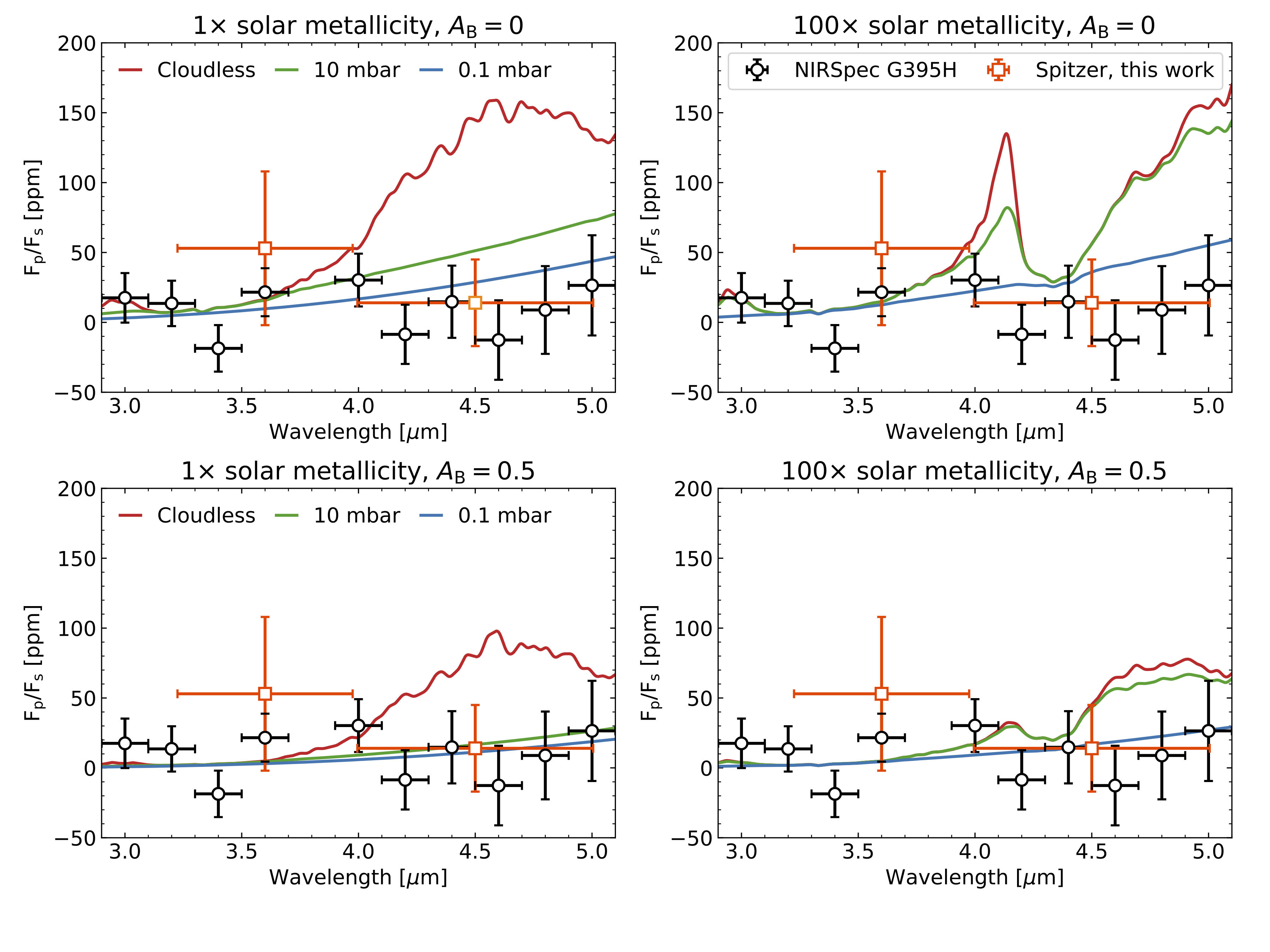}
\caption{Planet-to-star flux ratio spectrum of GJ\,3470\,b (black circles) compared to SCARLET self-consistent atmospheric models for atmospheric metallicites of 1 and 100 times solar, cloud top pressures of 100\,bar (red), 10\,mbar (green), and 0.1\,mbar (blue), and Bond albedos of 0 and 0.5. High-altitude clouds that are opaque at the wavelengths covered by NIRSpec G395H, and/or an elevated Bond albedo, are needed to reproduce the lack of observed spectral features and the non-detection of an eclipse. The measured Spitzer eclipse depths measured with POET (orange squares) are shown for comparison. \label{fig:SC_mods}}
\end{figure*}

We compare the self-consistent models to the data in Figure \ref{fig:SC_mods}. For the $A_\mathrm{B} = 0$ cases, only solar metallicity and clouds $p<10$\,mbar, or 100$\times$ solar with clouds $p<0.1$\,mbar can qualitatively reproduce the low thermal emission observed at the wavelengths of G395H NRS2. When increasing the Bond albedo to 0.5, thus decreasing the planet's overall energy budget, we find that all models, with the exception of the 1$\times$ solar cloudless scenario, qualitatively match the observations. Therefore, it seems that both models with an elevated cloud cover and/or a high albedo can explain the non-detection of thermal emission over the NIRSpec G395H wavelength range. Notably, all our models predict negligible thermal emission at the wavelengths of NRS1 due to the strong methane feature centered at 3.3$\mu$m, the absence of which was needed to explain the elevated 3.6$\mu$m Spitzer datapoint in \citet{BennekeSubNeptuneExoplanetLowmetallicity2019}. Further observations over the G395H NRS2 wavelength, as well as complementary observations deeper in the infrared with MIRI LRS ($\lambda = 5$--$12\,\mu$m) where the planet-to-star contrast is more favourable, would help distinguish between competing scenarios. 

\subsection{Potential Aerosols in the Atmosphere of GJ 3470 b}

GJ 3470 b joins the collection of lower temperature planets \citep[$<$700 K; GJ 1214b and GJ 436b from][respectively]{Kempton2023ReflectiveMetalrichAtmosphere, Mukherjee2025JWSTPanchromaticThermal} that have dayside temperatures that do not exceed their equilibrium temperatures calculated assuming an albedo of zero\added{ and full heat redistribution}.  This is in comparison with hotter planets, which typically have dayside temperatures that exceed their equilibrium temperatures \citep{Mukherjee2025JWSTPanchromaticThermal}; models have predicted more efficient heat redistribution on cooler planers \citep{Showman2020AtmosphericDynamicsHot} which could contribute to the difference between these warm planets and hotter planets.  Beyond the cooler dayside temperatures, all three orbit an M dwarf host star, ranging from an M2 for GJ 3470 b to an M4.5 for GJ 1214 b.  They also have comparable equilibrium temperatures, between 500 and 700 K. Empirical evidence indicates that transmission spectra become mostly flat and featureless at these equilibrium temperatures \citep{Roy2025DiversityHazinessChemistry, Brande2024CloudsClarityRevisiting}. 

For GJ 3470 b, the colder dayside temperature is due to some combination of higher albedo and circulation of heat away from the dayside \citep[e.g.][]{Cowan2011StatisticsAlbedoHeat}.  While the forward models are consistent with some type of aerosols, given the data for GJ 3470 b, we can not conclusively break the degeneracy between the two. However, the data for GJ 1214 b allowed \citet{Kempton2023ReflectiveMetalrichAtmosphere} to measure a Bond albedo of 0.51 $\pm$ 0.06, while \citet{Malsky2025CloudsHazesGJ} measured a Bond albedo of 0.42 $\pm$ 0.11.  Again, no known aerosol is confirmed to be able to induce such a high bond albedo at the temperatures of GJ 1214 b, although \citet{Ohno2024PhotochemicalHazesExoplanetary} suggests diamonds as a possible source.  For GJ 436 b, \citet{Mukherjee2025JWSTPanchromaticThermal} were only able to calculate a 3$\sigma$ upper limit of 0.66 for its Bond albedo; they did not get a constraint on the lower bound of the Bond albedo.  Given the very similar equilibrium temperatures as well as host star flux, similar chemistry could occur in the atmospheres of all three sub-Neptunes, as  temperature is the primary driver of the species of aerosols found in exoplanets \citep{GaoAerosolsExoplanetAtmospheres2021}. However, GJ 1214 b does have the most muted transmission spectrum of the three, which could be indicative of a different mechanism for cooling the day side.  But while the albedos of GJ 436 b and GJ 3470 b remain unknown due to the degeneracy between albedo and heat redistribution, the other similarities between the observations of the planets, including their cool day side temperatures and relatively featureless and ``flat'' transmission spectra in comparison to the whole exoplanet population, suggests that the same unknown aerosol in GJ 1214 b's atmosphere could also exist in the atmosphere of GJ 3470 b and GJ 436 b. Future work in modeling or lab experiments could help constrain the nature of this unknown aerosol. 

Beyond these three planets, if indeed all three contain the same aerosol, would other sub-Neptunes at these temperatures also have this aerosol?  If so, they would also have cooler dayside temperatures, thus making them more difficult to study in emission.  For GJ 3470 b specifically, observing the predicted eclipse with MIRI could help constrain the atmosphere, as would a full phase-curve.  To determine if cooler daysides are indeed a trend, we will need to detect and measure the dayside emission from a larger sample of warm sub-Neptunes.  



\section{Conclusions}
We did not detect statistically significant evidence of an eclipse in our JWST NIRSpec/G395H observations of GJ 3470 b, which could indicate that 
1) our observing window did not catch the secondary eclipse or 2) that the eclipse is too shallow for a robust detection.  If the observations did overlap with the eclipse timing calculated from the RVs and our new analysis of TESS data, then the non-detection implies that GJ 3470 b has a cool dayside temperature.  As this would be the third  sub-Neptune around 600 to 700 K in equilibrium temperature with a cool dayside, our result hints at a shared cause, including the possibility of a type of cloud or haze whose formation peaks around those temperatures.

To confirm these results, we would need either MIRI observations or more sensitive NIR eclipse observations where an eclipse is confidently detected; a phase curve with JWST would allow for an estimate of the bond albedo.  More RV measurements to improve the orbit fit could also help.  Additionally, observations of other sub-Neptunes in this temperature range could reveal whether the cool dayside temperatures are indeed common.

\software{SpectRes \citep{CarnallSpectResFastSpectral2017}, NumPy \citep{oliphant2006guide, van2011numpy},    Matplotlib \citep{Hunter:2007}, astropy \citep{CollaborationAstropyCommunityPython2013}}

\section*{Acknowledgements}
We thank the anonymous referee for their helpful comments.

J.D.T. was supported by NASA through Grant/Contract No. G06165 issued through the TESS General Investigator Program. 
This project was undertaken with the financial support of the Canadian Space Agency through grant 18JWSTGTO2.
LA ackowledges support from the Canadian Space Agency (CSA) grant 22EXPJWST. L.-P.C. acknowledges support from Mitacs through the Mitacs Accelerate program, in partnership with the Montreal Planetarium, and from the Canadian Space Agency through grants 25JWGO4B01 and 25JWGO4B03.
L.D. acknowledge support from the Natural Sciences and Engineering Research Council (NSERC) through the Discovery Grant (RGPIN-2026-05075), the University of Waterloo Faculty of Science, the Waterloo Centre for Astrophysics, the Trottier Family Foundation.
C.P.-G. acknowledges support from the E. Margaret Burbidge Prize Postdoctoral Fellowship from the Brinson Foundation, and from the Suzuki Postdoctoral Fellowship.
 S.P.\ acknowledges support from the Swiss National Science Foundation under grant 51NF40\_205606 within the framework of the National Centre of Competence in Research PlanetS. 
 D.J.\ is supported by NRC Canada and by an NSERC Discovery Grant.

\bibliography{MyLibrary,collab-bib}{}
\bibliographystyle{aasjournal}

\appendix 
\restartappendixnumbering

\section{TESS Transit Timings} \label{app:TESS}
\begin{figure}[!htp]
    \centering
    \includegraphics[width=0.65\linewidth]{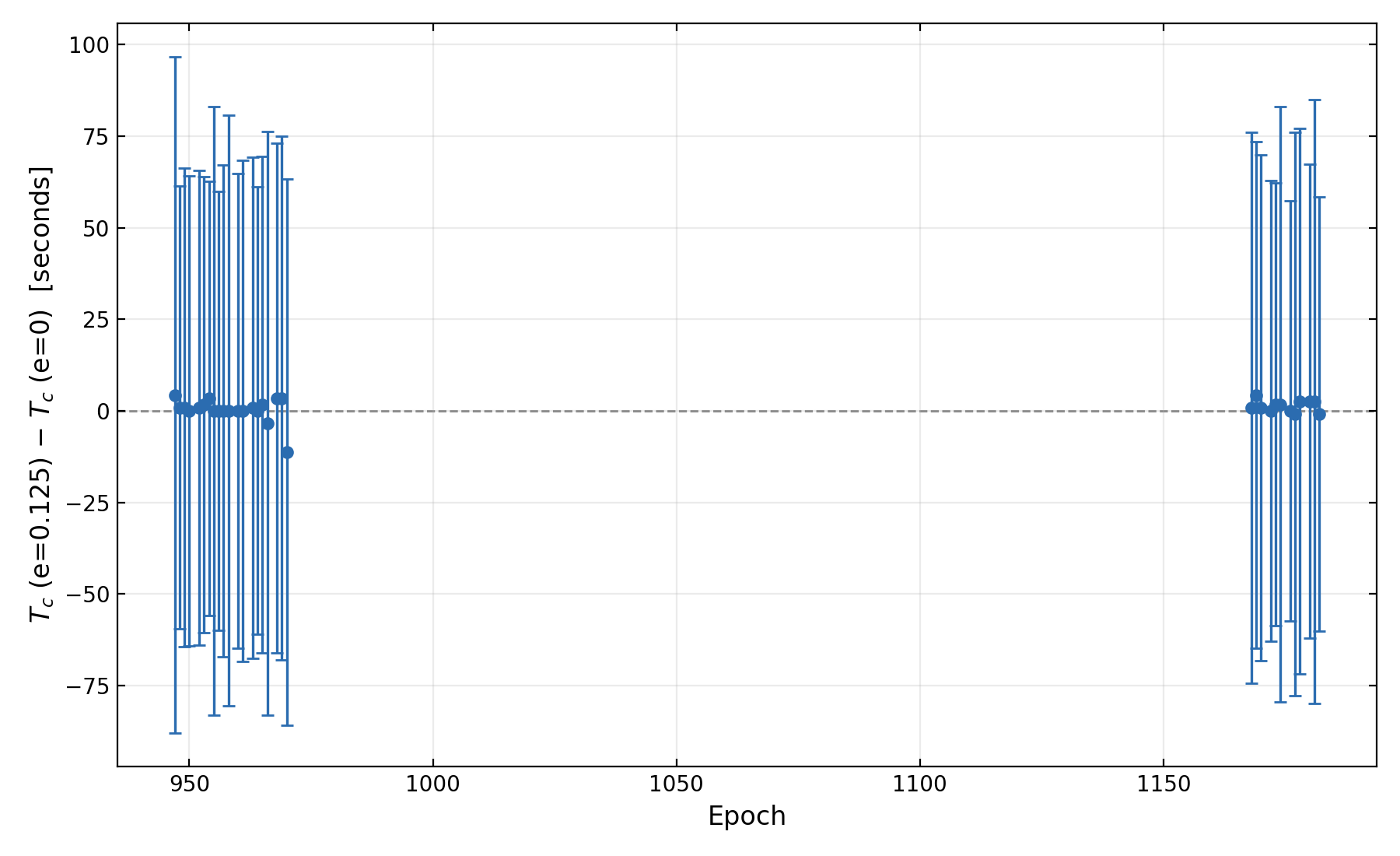}
    \caption{Differences in the derived mid-transit times between the circular orbit and the eccentric orbit. The mean difference between the two cases is 0.70 seconds and the median transit error is $\sim$69 seconds. Therefore, the timing between the two cases are consistent wit each other.}
    \label{fig:Tc_diff}
\end{figure}

The mid-transit time for each TESS transit fit for a fixed circular orbit ($e$=0, $\omega$=0$^{\circ}$) and an eccentric orbit ($e$=0.125, $\omega$=$-83.4^{\circ}$) can be found in Table \ref{tb:TESS_mid_combined}. 
 The difference in the mid-transit times derived between $e$=0 and $e\!\neq$0 cases is on average 0.7 seconds \ref{fig:Tc_diff}). This difference is negligible and well within 1$\sigma$ as the average derived error on $t_{c}$ is $\sim$69 seconds. See Section \ref{sec:TESS_timing} for more details on the modeling. 

\begin{figure}[p]
    \centering
    \includegraphics[width=0.8\linewidth]{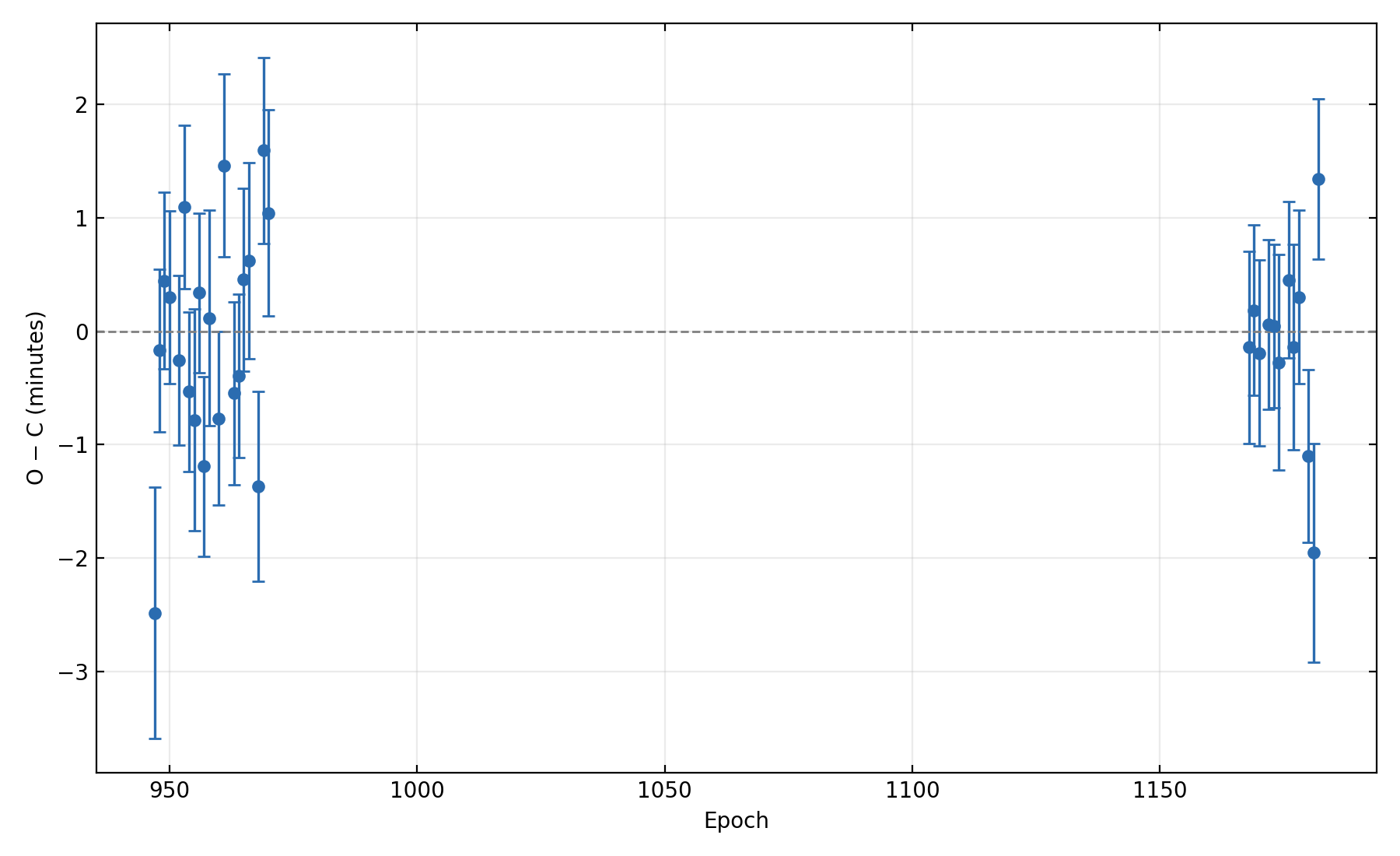}
    \caption{O-C Plot for the GJ 3470 b TESS mid-transit times. }
    \label{fig:oc}
\end{figure}

We also searched for TTVs in the data using the procedure outlined in \cite{Larsen2026}. The observed
minus calculated (O-C) plot for the fixed circular orbit (the eccentric orbit O-C plot is nearly identical) can be found in Figure \ref{fig:oc}. We performed a reduced chi-squared ($\chi_{red}^2$) test on the O-C and found a $\chi_{red}^2=1.13$, indicating that the O-C scatter is consistent with the measurement errors. Finally, we produced a Lomb-Scargle (LS) periodogram to search for any periodicity in the O-C plot. We find no evidence of periodicity in the LS as no signal is above the standard False-Alarm Probability (FAP) rates. From both of these tests, we find no evidence of TTVs. The same result holds for the eccentric orbit.    

\begin{figure}[p]
    \centering
    \includegraphics[width=0.8\linewidth]{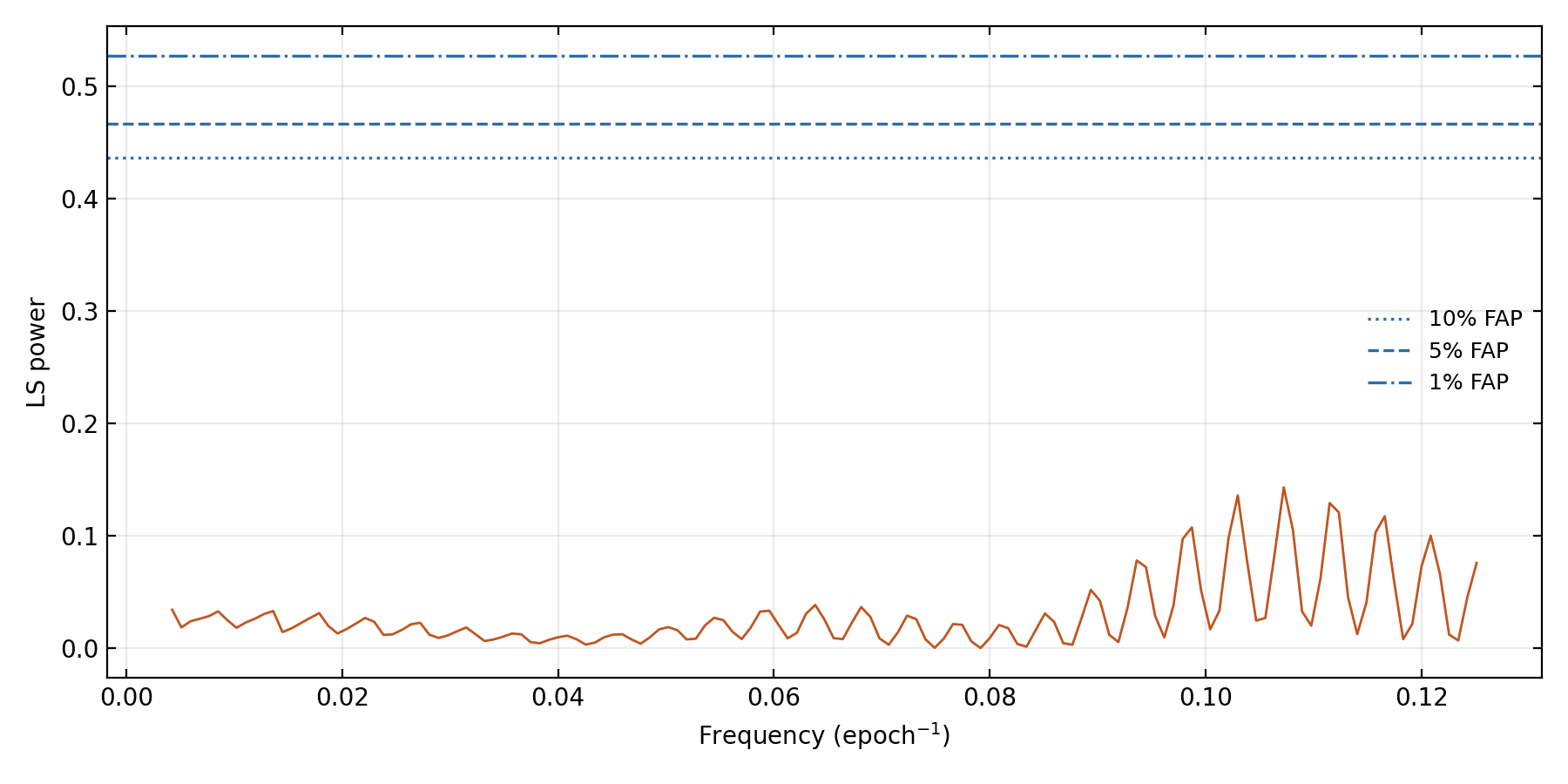}
    \caption{Lomb-Scargle periodogram of the GJ 3470 b O-C plot. The standard False-Alarm Probabilities (FAP) of 1$\%$, 5$\%$, and 10$\%$ are shown. No signal is found above the FAP values. Therefore, we find no evidence of periodicity in the O-C plot.}
\end{figure}

\begin{table}[!htb]
    \caption{Individual TESS mid-transit times for GJ 3470b derived using EXOMOP for a fixed circular orbit ($e$=0, $\omega$=0$^{\circ}$) and an eccentric orbit ($e$=0.125, $\omega$=$-83.4^{\circ}$)}
    \centering
    \begin{tabular}{ccccc}
    \hline
     & \multicolumn{2}{c}{$e$=0, $\omega$=0$^{\circ}$} & \multicolumn{2}{c}{$e$=0.125, $\omega$=$-83.4^{\circ}$} \\
    \cline{2-3} \cline{4-5}
Epoch & T$_{c}$ (BJD$_{TDB}$) & 1$\sigma$ Error & T$_{c}$ (BJD$_{TDB}$) & 1$\sigma$ Error \\
    \hline
    \hline
947  & 2459500.53395 & 0.00077 & 2459500.53400 & 0.00074 \\
948  & 2459503.87221 & 0.00050 & 2459503.87222 & 0.00049 \\
949  & 2459507.20929 & 0.00054 & 2459507.20930 & 0.00053 \\
950  & 2459510.54584 & 0.00053 & 2459510.54584 & 0.00052 \\
952  & 2459517.21876 & 0.00052 & 2459517.21877 & 0.00054 \\
953  & 2459520.55635 & 0.00050 & 2459520.55637 & 0.00052 \\
954  & 2459523.89187 & 0.00049 & 2459523.89191 & 0.00048 \\
955  & 2459527.22835 & 0.00068 & 2459527.22835 & 0.00068 \\
956  & 2459530.56578 & 0.00049 & 2459530.56578 & 0.00049 \\
957  & 2459533.90137 & 0.00055 & 2459533.90137 & 0.00055 \\
958  & 2459537.23893 & 0.00066 & 2459537.23893 & 0.00066 \\
960  & 2459543.91162 & 0.00053 & 2459543.91162 & 0.00053 \\
961  & 2459547.24982 & 0.00056 & 2459547.24982 & 0.00056 \\
963  & 2459553.92173 & 0.00056 & 2459553.92174 & 0.00056 \\
964  & 2459557.25849 & 0.00050 & 2459557.25849 & 0.00050 \\
965  & 2459560.59573 & 0.00056 & 2459560.59575 & 0.00055 \\
966  & 2459563.93250 & 0.00060 & 2459563.93246 & 0.00070 \\
968  & 2459570.60442 & 0.00058 & 2459570.60446 & 0.00056 \\
969  & 2459573.94313 & 0.00057 & 2459573.94317 & 0.00060 \\
970  & 2459577.27940 & 0.00063 & 2459577.27927 & 0.00059 \\
1168 & 2460237.93570 & 0.00059 & 2460237.93571 & 0.00064 \\
1169 & 2460241.27258 & 0.00052 & 2460241.27263 & 0.00061 \\
1170 & 2460244.60897 & 0.00057 & 2460244.60898 & 0.00056 \\
1172 & 2460251.28245 & 0.00052 & 2460251.28245 & 0.00051 \\
1173 & 2460254.61909 & 0.00050 & 2460254.61911 & 0.00049 \\
1174 & 2460257.95552 & 0.00066 & 2460257.95554 & 0.00067 \\
1176 & 2460264.62933 & 0.00048 & 2460264.62933 & 0.00046 \\
1177 & 2460267.96557 & 0.00063 & 2460267.96556 & 0.00063 \\
1178 & 2460271.30253 & 0.00053 & 2460271.30256 & 0.00068 \\
1180 & 2460277.97486 & 0.00053 & 2460277.97489 & 0.00053 \\
1181 & 2460281.31092 & 0.00067 & 2460281.31095 & 0.00068 \\
1182 & 2460284.64986 & 0.00049 & 2460284.64985 & 0.00048 \\
    \hline
    \end{tabular}
    \label{tb:TESS_mid_combined}
\end{table}

\section{Spitzer Individual Eclipses} \label{app:spitzer}

\begin{figure}[h]
    \centering
    \includegraphics[width=0.7\linewidth]{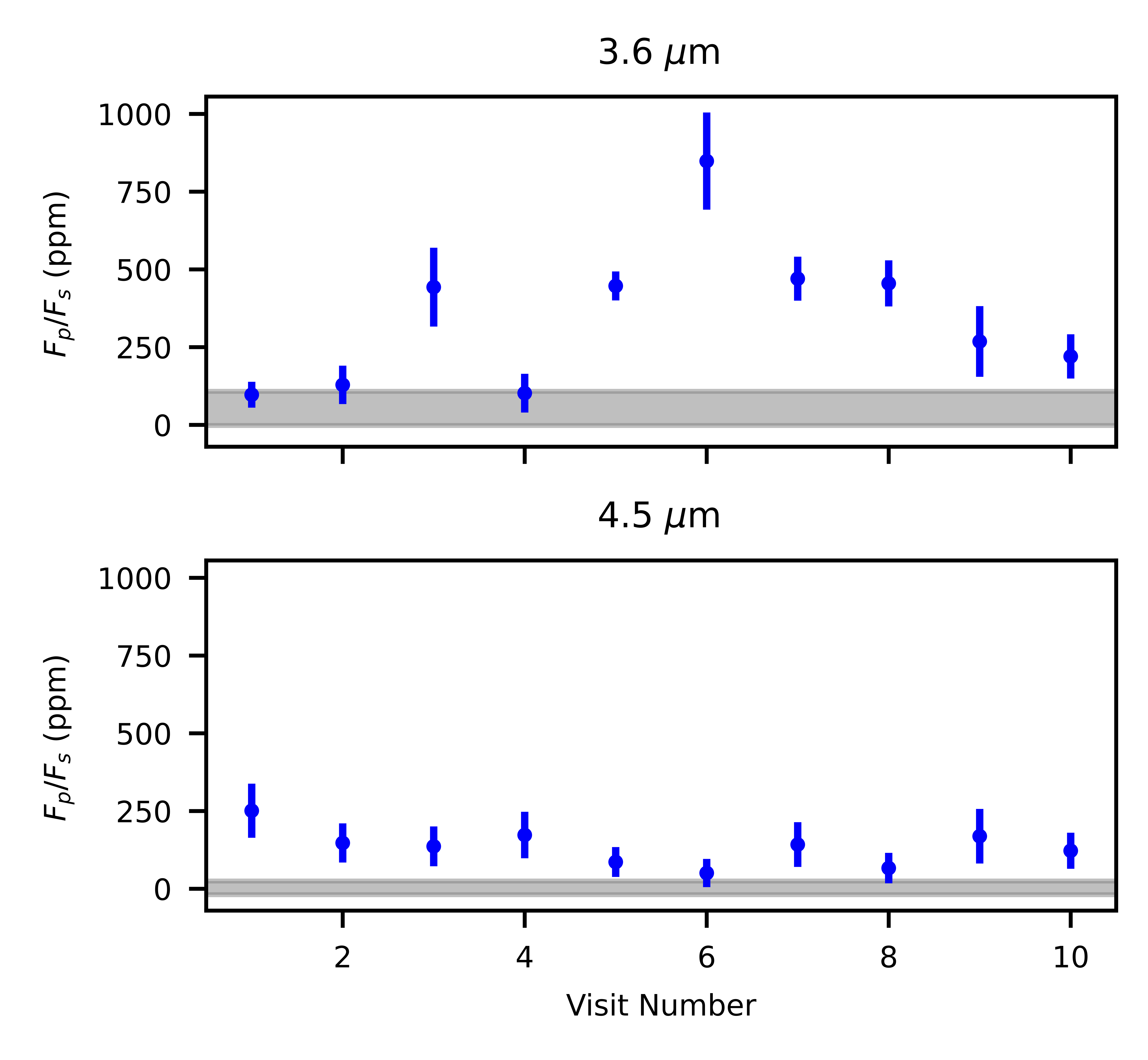}
    \caption{Eclipse depths from each individual Spitzer observation (blue) overlaid on the 1$\sigma$ confidence region from the joint fit (gray). There is significant scatter in the 3.6 $\mu$m eclipse depths, highlighting the correlated noise at this wavelength. As noted in the text, the individual eclipses have low signal and inconsistent timings; these eclipse depths should be treated with caution and the joint fit should be treated as the true measurement.}
    \label{fig:spitzer_ind}
\end{figure}

In Figure \ref{fig:spitzer_ind} we show the individual eclipse depths for each Spitzer observation to highlight the variability in eclipse depths, particularly at 3.6 $\mu$m. 
Note that, because single eclipses are very low signal and more prone to correlated noise, the locations of the eclipses are poorly constrained and inconsistent between visits.
The joint fit and the resulting eclipse depths given in the main text (Section \ref{sec:spitzerfit}), where eclipse timing consistency is enforced, should be treated as the true planetary brightness.

\added{
\section{Data for Eclipse Fits with Varying Midpoints}\label{app:7runs}
In table \ref{tab:7runs}, we report the eclipse depths measured at each wavelength for the seven eclipse fits.  The seven eclipses sample the parameter space between the circular and elliptical orbital solutions with regards to eclipse midpoint time.

\begin{table*}\label{tab:7runs}

\centering
\scriptsize
\setlength{\tabcolsep}{3pt}
\caption{Eclipse depths (ppm) for each fit.  The seven eclipses sample the parameter space between the circular and elliptical orbital solutions with regards to eclipse midpoint time.}
\label{tab:eclipse_depths}
\begin{tabular}{ccccr@{}lr@{}lr@{}lr@{}lr@{}lr@{}lr@{}lr@{}lr@{}lr@{}l}
\hline\hline
$t_{\rm ecl}$ & Eclipse start & Eclipse end & Phase at & \multicolumn{2}{c}{3.0} & \multicolumn{2}{c}{3.2} & \multicolumn{2}{c}{3.4} & \multicolumn{2}{c}{3.6} & \multicolumn{2}{c}{4.0} & \multicolumn{2}{c}{4.2} & \multicolumn{2}{c}{4.4} & \multicolumn{2}{c}{4.6} & \multicolumn{2}{c}{4.8} & \multicolumn{2}{c}{5.0} \\
(MJD) & (MJD) & (MJD) & eclipse midpoint & \multicolumn{20}{c}{Wavelength ($\mu$m)} \\
\hline
60252.4507 & 60252.4117 & 60252.4898 & 0.5000 & $3$ & $^{+13}_{-14}$ & $3$ & $^{+13}_{-12}$ & $10$ & $^{+12}_{-12}$ & $3$ & $^{+13}_{-13}$ & $5$ & $^{+15}_{-15}$ & $-12$ & $^{+17}_{-16}$ & $-16$ & $^{+20}_{-20}$ & $-3$ & $^{+22}_{-22}$ & $19$ & $^{+25}_{-24}$ & $-1$ & $^{+27}_{-28}$ \\
60252.4557 & 60252.4167 & 60252.4948 & 0.5015 & $13$ & $^{+14}_{-14}$ & $5$ & $^{+13}_{-13}$ & $6$ & $^{+13}_{-13}$ & $0$ & $^{+14}_{-13}$ & $17$ & $^{+15}_{-15}$ & $-25$ & $^{+17}_{-17}$ & $-27$ & $^{+21}_{-21}$ & $5$ & $^{+23}_{-23}$ & $4$ & $^{+25}_{-25}$ & $10$ & $^{+30}_{-30}$ \\
60252.4607 & 60252.4217 & 60252.4998 & 0.5030 & $20$ & $^{+15}_{-15}$ & $2$ & $^{+14}_{-14}$ & $-6$ & $^{+14}_{-14}$ & $6$ & $^{+14}_{-14}$ & $20$ & $^{+15}_{-16}$ & $-23$ & $^{+17}_{-18}$ & $-22$ & $^{+21}_{-21}$ & $-9$ & $^{+23}_{-24}$ & $-6$ & $^{+27}_{-27}$ & $16$ & $^{+30}_{-29}$ \\
60252.4657 & 60252.4267 & 60252.5048 & 0.5045 & $22$ & $^{+15}_{-15}$ & $13$ & $^{+14}_{-14}$ & $0$ & $^{+14}_{-14}$ & $9$ & $^{+15}_{-15}$ & $20$ & $^{+16}_{-15}$ & $-23$ & $^{+17}_{-18}$ & $-23$ & $^{+22}_{-21}$ & $-10$ & $^{+24}_{-24}$ & $-5$ & $^{+27}_{-26}$ & $15$ & $^{+30}_{-30}$ \\
60252.4707 & 60252.4317 & 60252.5098 & 0.5060 & $31$ & $^{+16}_{-17}$ & $20$ & $^{+15}_{-15}$ & $2$ & $^{+15}_{-15}$ & $22$ & $^{+16}_{-16}$ & $37$ & $^{+18}_{-17}$ & $-12$ & $^{+20}_{-20}$ & $-16$ & $^{+24}_{-24}$ & $-24$ & $^{+26}_{-26}$ & $-14$ & $^{+29}_{-29}$ & $24$ & $^{+33}_{-33}$ \\
60252.4757 & 60252.4367 & 60252.5148 & 0.5075 & $19$ & $^{+18}_{-18}$ & $10$ & $^{+17}_{-17}$ & $-8$ & $^{+17}_{-16}$ & $23$ & $^{+17}_{-17}$ & $23$ & $^{+19}_{-19}$ & $-28$ & $^{+21}_{-22}$ & $-24$ & $^{+26}_{-26}$ & $-27$ & $^{+29}_{-29}$ & $-31$ & $^{+33}_{-32}$ & $20$ & $^{+37}_{-37}$ \\
60252.4807 & 60252.4417 & 60252.5198 & 0.5090 & $-9$ & $^{+20}_{-20}$ & $-17$ & $^{+19}_{-19}$ & $-35$ & $^{+19}_{-19}$ & $-3$ & $^{+19}_{-19}$ & $6$ & $^{+22}_{-22}$ & $-26$ & $^{+23}_{-24}$ & $-6$ & $^{+29}_{-29}$ & $-23$ & $^{+32}_{-33}$ & $-10$ & $^{+37}_{-36}$ & $34$ & $^{+41}_{-41}$ \\
\hline
\end{tabular}
\end{table*}

}

\end{document}